\documentclass[11pt,a4paper]{article}
\usepackage{jheppub}
\usepackage{xcolor}
\usepackage{amsmath,amssymb,amsfonts}
\usepackage{physics}
\usepackage{bbm}
\usepackage{graphicx}
\usepackage{svg}
\graphicspath{{./images}}
\usepackage{subcaption}
\usepackage{array}
\usepackage{tikz}
\usetikzlibrary{arrows.meta, positioning}
\usepackage{url}
\usepackage{multirow}
\usepackage{tabularray}
\usepackage{adjustbox}
\usepackage{comment}
\usepackage{tabularx}
\usepackage{slashed}
\usepackage{tcolorbox}
\newcolumntype{Y}{>{\centering\arraybackslash}X}
\usepackage{makecell}
\usepackage[normalem]{ulem}
\newcommand{\eq}[1]{eq.~(\ref{#1})}

\newcommand{\bea}{\begin{eqnarray}}
\newcommand{\eea}{\end{eqnarray}}

\def\stw{s_{\theta_W}}
\def\ctw{c_{\theta_W}}
\def\ttw{t_{\theta_W}}
\newcommand{\nn}{\nonumber}
\usepackage{hyperref}

\begin{document}

\definecolor{lime}{HTML}{A6CE39}
\DeclareRobustCommand{\orcidicon}{\hspace{-1mm}
	\begin{tikzpicture}
	\draw[lime, fill=lime] (0,0) 
	circle [radius=0.12] 
	node[white] {{\fontfamily{qag}\selectfont \tiny \,ID}};
	\draw[white, fill=white] (-0.0525,0.095) 
	circle [radius=0.007];
	\end{tikzpicture}
	\hspace{-3mm}
}

\foreach \x in {A, ..., Z}{\expandafter\xdef\csname orcid\x\endcsname{\noexpand\href{https://orcid.org/\csname orcidauthor\x\endcsname}
		{\noexpand\orcidicon}}
}
\newcommand{\orcidauthorA}{0009-0009-3206-9970}
\newcommand{\orcidauthorB}{0000-0002-6493-7295}
\newcommand{\orcidauthorC}{0000-0003-4398-4698}
\newcommand{\orcidauthorD}{0000-0002-7792-977X}

\title{The high-energy SMEFT fit}
\preprint{TIFR/TH/26-39}
%%%%%%%%%%%%%%
\author[a]{Sourav Bera\orcidA{}}
\author[b,c]{Shankha Banerjee\orcidB{}}
\author[a]{Rick S Gupta\orcidC{}}
\author[b]{Satyajit Seth\orcidD{}}
\affiliation[a]{Department of Theoretical Physics, Tata Institute of Fundamental Research, Homi Bhabha Road, Colaba, Mumbai 400005, India}
\affiliation[b]{The Institute of Mathematical Sciences, Taramani, 600113 Chennai, India}
\affiliation[c]{Homi Bhabha National Institute, Training School Complex, Anushakti Nagar, Mumbai 400094,
India}
%%%%%%%%%%%%%%%

\emailAdd{sourav.bera@tifr.res.in}
\emailAdd{shankhab@imsc.res.in}
\emailAdd{rsgupta@theory.tifr.res.in}
\emailAdd{seth@imsc.res.in}
%%%%%%%%%%%%%%%% Abstract %%%%%%%%%%%%%%%%%%%%%%%%%%%%%%%
\begin{abstract}
 {The strongest indirect bounds on the scale of new physics arise from effects that grow with energy with respect to the Standard Model (SM). Focussing on processes that probe the electroweak and Higgs sectors---namely the diboson production processes, $p p \to W^+W^-,\, W^{\pm}Z,\,W^{\pm}h,\, Zh$, and the weak boson fusion production of Higgs bosons, $pp \to hjj$---we perform a combined fit to obtain projected constraints on the Wilson coefficients that give the leading contributions in the high-energy limit. In this limit, the dominant contributions to all the above processes in the dimension-6 SMEFT arise from a set of only four operators in the Warsaw basis. Combining the bounds from the above-mentioned processes is imperative to eliminate flat directions in this 4-dimensional space. For the $pp \to W^+W^-$ process, we perform a dedicated collider analysis in the $W \to \ell \nu$ $(\ell = e, \mu, \tau)$ decay channels to obtain the bounds. For the other processes, we use results from previous studies. Our final projections are up to an order of magnitude stronger than the LEP results and can be translated into a lower bound on the scale of new physics of 3.5 -- 8 TeV at the HL-LHC.}
 \end{abstract}

%%%%%%%%%%%%%%%%%%%%%%%%%%%%%%%%%%%%%%%%%%%%%%%%%%%%%%%%%
\maketitle
\setcounter{page}{0}
\pagenumbering{arabic}

\section{Introduction}
\label{sec:introduction}

The Large Hadron Collider (LHC) is probing the laws of nature at the most fundamental scale  ever accessed experimentally. In the absence of direct evidence for   new physics, global fits~\cite{Ellis:2018gqa,Almeida:2019EWFit,Biekotter:2018rhp,deBlas:2019HiggsEW,Dawson:2020oco,Ellis:2020unq,Almeida:2022EWLegacy,Celada:2024SMEFiT,Elmer:2025SFitter,deBlas:2026HEPfit,CMS:2026GlobalSMEFT,ATLAS:2026GlobalSMEFT} to the Standard Model Effective Field Theory (SMEFT) at the dimension-6 (D6) level~\cite{Grzadkowski:2010es} provide an efficient way to summarise  LHC results. These global fits, however, involve a large number of Wilson coefficients (WCs). For instance, even if we restrict ourselves to   only Higgs  and electroweak observables, depending on the flavour assumptions, there are  about  20 contributing operators at the D6 level~\cite{Gupta:2014rxa,Ellis:2018gqa,Biekotter:2018rhp,Almeida:2019EWFit,Dawson:2020oco}. It is hard to visualise results in such a high-dimensional space. It is therefore interesting, as a complementary exercise, to develop a framework where the dimensionality of this space can be reduced   while still preserving    important information about the ultraviolet (UV) physics being constrained---such as the allowed  scale of new physics. One way to achieve this is to consider specific UV scenarios such as universal theories (see for instance, Ref.~\cite{Wells:2015uba})  or composite models~\cite{Giudice:2007fh} where  only a subset of these operators is generated with WCs much larger than the others. This, however, makes the results model-dependent.  In this work, we propose a model-agnostic way to achieve this reduction  by considering the subset of observables sensitive to the leading energy-growing SMEFT contributions relative to the Standard Model of particle physics (SM)~\cite{Hagiwara:1986vm, Hagiwara:1990WWZ, CMS:2015WW8TeV, ATLAS:2016WZ8TeV, Butter:2016GaugeHiggs, Zhang:2016WPair, Green:2017Multiboson, Biekotter:2014HiggsEFT, Falkowski:2015TGC, Baglio:2017WW, Farina:2016rws, Liu:2016StrongCoupling, Falkowski:2016LHCTGC, Panico:2017frx, Azatov:2016Helicity, Azatov:2017AnomalousTGC, Campanario:2015WHWZ, Campanario:2010WZjet, Accomando:2006WWandWZ, Franceschini:2017xkh, LiuWang:2018Diboson, Grojean:2018Diboson, Banerjee:2018bio, Banerjee:2019twi, Araz:2020zyh, Banerjee:2024ww}. These observables are the ones that are most sensitive to the scale of new physics being probed.

We now discuss why probing the high-energy tails of kinematic distributions can result in  the strongest bounds on the scale of new physics, and thus precision constraints on SMEFT operators~\cite{Farina:2016rws,Franceschini:2017xkh, Grojean:2013nya}. Consider, for instance, the contribution of the D6 SMEFT operators to the high-energy bin of a kinematical distribution, 
\begin{equation}
\label{eqn1}
N_{\rm EFT} \sim N_{\mathrm{SM}}
  \left[1
    + \sum_i \alpha_i\, c''_i\, \frac{m_Z^2}{\Lambda^2}+\sum_i \beta_i\, c'_i\, \frac{m_Z E}{\Lambda^2}
    + \sum_i \gamma_i\,  c_i\, \frac{E^2}{\Lambda^2}
    + \cdots
  \right].
\end{equation}
Here $N_{\rm SM}$ and $N_{\rm EFT}$ are the expected number of events under the SM and SM+SMEFT hypotheses, respectively, in a given bin, and $c''_i,\, c'_i$ and $c_i$ are the SMEFT WCs. $E$ is the typical energy of the hard scattering in the bin. Further, $m_Z$ is the $Z$-boson mass, $\Lambda$ is the cut-off scale of the EFT, $\alpha_i$, $\beta_i$ and $\gamma_i$ are dimensionless numerical coefficients that depend on the process and the bin, and the dots denote terms of higher order in $1/\Lambda^2$, such as the squared D6 contributions and dimension-8 (D8) effects. Here we have shown the leading interference contributions that are linear in the SMEFT WCs. Notice, first of all, that at typical LHC energies, $E \sim 1 {\rm~TeV}$, and for comparable coefficients, the contributions of the unprimed WCs, $c_i$,   are larger than those due to the primed ones by a factor of 10-100. Thus, the EFT contributions from the unprimed WCs give by far the strongest bounds on the new physics scale. For instance, an experimental sensitivity of ${\cal O}(10 \%)$ at an $E \sim 1 {\rm~TeV}$, with $\gamma_i c_i \sim 1$, allows us to probe scales $\sim 3$ TeV. To obtain a bound of the same order from low-energy measurements at $E \sim m_Z$, per-mille-level sensitivity is required in the low-energy measurements.

As the strongest bounds on the EFT cut-off arise from deviations in the high-energy tails, where a subset of WCs dominates by orders of magnitude, we have a model-agnostic rationale for reducing the number of coefficients in our fit. We identify five different processes in Higgs and electroweak physics; namely, Higgs-strahlung, $pp \to Wh,\, Zh$; weak boson fusion (WBF) production of the Higgs boson, $pp \to hjj$; and diboson production, $pp \to W^+W^-,\, W^{\pm}Z$, that can probe SMEFT effects that grow with energy~\cite{Hagiwara:1986vm, Hagiwara:1990WWZ,CMS:2015WW8TeV,ATLAS:2016WZ8TeV, Butter:2016GaugeHiggs, Zhang:2016WPair, Green:2017Multiboson,  Biekotter:2014HiggsEFT, Falkowski:2015TGC, Baglio:2017WW,Farina:2016rws, Liu:2016StrongCoupling, Falkowski:2016LHCTGC, Panico:2017frx, Azatov:2016Helicity, Azatov:2017AnomalousTGC, Campanario:2015WHWZ, Campanario:2010WZjet, Accomando:2006WWandWZ, Franceschini:2017xkh, LiuWang:2018Diboson, Grojean:2018Diboson, Banerjee:2018bio, Banerjee:2019twi, Araz:2020zyh, Banerjee:2024ww}. Keeping only the leading terms in the high-energy limit allows us to reduce the number of contributing D6 operators to only four in the Warsaw basis~\cite{Banerjee:2018bio, Franceschini:2017xkh, Chanowitz:1985hj}.  In this work, we study the bounds on this 4-dimensional space by combining  high-luminosity LHC (HL-LHC) projections from all these channels.

Finally, let us make an important remark regarding the interpretation of deviations in the high-energy tails within the EFT framework.  Notice that  \eq{eqn1} implies that for  the ${\cal O}(1)$ WCs expected in weakly coupled UV completions, the relative deviation in any bin would be smaller than ${\cal O}(1)$  as long as we are within the regime  of validity of the EFT description, \textit{i.e.} $E< \Lambda$. If the relative experimental uncertainty in the high-energy bins is much larger than ${\cal O}(1)$, only deviations of this size can be detected, and an EFT interpretation is  therefore not valid for weakly coupled UV completions.  As we enter the HL-LHC era of higher luminosities, we would be able to achieve the accuracy required to allow EFT interpretations of deviations in the tails of energy-sensitive distributions.

The paper is organised as follows. In Sec.~\ref{sec:processes}, we identify the processes included in the fit and list the contributing D6 SMEFT operators in the high-energy limit. We provide a brief overview of each of these processes from previous studies in Sec.~\ref{sec:inputs}. In Sec.~\ref{sec:WWanalysis}, we perform a thorough collider analysis of the $pp \to W^+W^-$ process. We perform a combined fit to the above mentioned processes and present the results in Sec.~\ref{sec:results}. Finally, we conclude in Sec.~\ref{sec:concl}.

\section{High-energy observables and contributing operators}
\label{sec:processes}

\subsection{Processes included in the fit}
In this section, we identify the set of Higgs and electroweak processes that receive high-energy corrections from D6 SMEFT operators and can thus result in strong bounds on the new physics scale. We only include observables in Higgs and electroweak physics, \textit{i.e.} observables that probe new physics modifying the masses and interactions of the $W,Z$ and Higgs bosons. This gives the following list of processes.\footnote{Following this criterion, we do not include the $qq \to ff$ processes, where $q$ is an initial state quark and $f=q, \ell$ is a SM quark or lepton. This  process  was, in fact, used as an example in Ref.~\cite{Farina:2016rws} to show how accurate measurements of the high-energy tail can result in strong bounds on the scale of new physics. For similar bounds on flavour violating four-fermion semi-leptonic operators, see Refs.~\cite{Angelescu:2020uug, Karmakar:2024gla}.}
\begin{enumerate}
  \item $W$- and $Z$-pole observables
  \item  Higgs production by gluon fusion followed by its standard decays
  \item Diboson production, $pp\to W^+W^-,\, W^{\pm}Z,\, ZZ,\, W^{\pm}\gamma,\, Z \gamma,\, \gamma \gamma$
  \item Higgs-strahlung, $pp\to Zh,\, W^{\pm}h$
  \item Higgs production by WBF, $pp\to hjj$
  \item $V=W,Z$ production by WBF, $pp\to Vjj$
  \end{enumerate}

Consider first the $W$- and $Z$-pole observables. While the LEP constraints on  these processes provide some of the strongest bounds on the scale of new physics, the LHC sensitivity to SMEFT effects in these channels is much smaller. One of the reasons for the lower sensitivity is precisely the fact that the invariant mass of the final state is fixed to the $W/Z$-mass and there is no $E^2/m_{W,Z}^2$ gain in sensitivity. Hence, the sensitivity is limited by the LHC systematics.

Similarly, in the production and decay of Higgs bosons, the final-state invariant mass is fixed to the Higgs mass. Therefore, these processes also cannot probe EFT effects that grow with energy.\footnote{Off-shell Higgs production, for instance $gg \to h^\star \to ZZ$, and the process $gg \to hj$ at high $p_T$, can probe the momentum dependence of the $h G_{\mu \nu} G^{\mu \nu}$ vertex. They do not, however, allow us to extract a more precise bound on this interaction compared to \emph{on-shell} Higgs production in gluon fusion. These processes can instead be used to distinguish the above Higgs--gluon interaction from a modification of the top-quark Yukawa coupling, which give the same on-shell rate but differ at energies above the top-quark threshold~\cite{Grojean:2013nya,Azatov:2014OffShell}.}

The other processes in the list do probe energy growth of EFT effects. The SMEFT corrections to the high-energy tails of the $pp \to ZZ,\, Z \gamma, \; \textrm{and} \; \gamma \gamma$ processes, however, arise only at the D8 level. For the  diboson and Higgs-strahlung processes, $W^+W^-$, $W^{\pm}Z$, $Zh$ and $W^{\pm}h$, the invariant mass of the final state can be well above the electroweak scale and probing EFT effects at the high-energy tails of the distributions results in precise bounds on the relevant D6 operators. As we would discuss in the next subsection, in the WBF production of Higgs or electroweak bosons, a large transverse momentum of the boson gives access to large momentum transfer, and EFT corrections in this regime can lead to strong constraints on the new physics scale. The five channels that will be included in our fit are the diboson production processes, $pp \to W^+W^-,\, W^{\pm}Z,\, Zh,\, W^{\pm}h$, and the WBF Higgs production, $pp \to h jj$.  We leave the inclusion of the $pp \to V jj$ processes for future work. As we discuss in the next subsection, the same four operators give corrections to these processes so that the exclusion of these processes does not lead to an exclusion of potential SMEFT operators that give high-energy corrections. Our final bounds on these four operators would therefore be conservative.

As far as the $pp \to W^{\pm}Z,\, W^{\pm}\gamma$ channels are concerned, the operator $\epsilon_{IJK} W^I_{\mu \nu}W^{J,\mu \rho} W^{K, \nu}_{\rho}$ does lead to energy-growing effects in the helicity channels where the two final-state gauge bosons are transverse with identical helicities. Since the dominant SM amplitudes have opposite helicities, however, this EFT contribution interferes only with the SM same-helicity amplitude, which is suppressed by $m_W^2/E^2$, so that in inclusive observables the interference does not grow with energy. To isolate the helicity channel that shows energy growth in the SMEFT, we need to go beyond inclusive observables and utilise interference resurrection techniques~\cite{Azatov:2016Helicity, Azatov:2017AnomalousTGC, Panico:2017frx}. Similar differential observables for the Higgs production channels can probe energy growth of the different helicity amplitudes; see  Refs.~\cite{Banerjee:2019pks, Banerjee:2019twi, Bera:2026ild}. In this work, we only include inclusive observables that are not sensitive to such effects. 
\subsection{Operators entering the fit: the high-energy primaries}

\begin{table}[t]
  \centering
  \renewcommand{\arraystretch}{1.4}
  \begin{tabular}{|l|}
    \hline
    \multicolumn{1}{|c|}{High-energy primary operators} \\
    \hline
    $\mathcal{O}_{Hq}^{(1)} =
      (H^\dagger i\overleftrightarrow{D}_\mu H)
      (\bar q_L\gamma^\mu q_L)$ \\
    $\mathcal{O}_{Hq}^{(3)} =
      (H^\dagger i\overleftrightarrow{D}^{\,I}_\mu H)
      (\bar q_L\sigma^I\gamma^\mu q_L)$ \\
    $\mathcal{O}_{Hu} =
      (H^\dagger i\overleftrightarrow{D}_\mu H)
      (\bar u_R\gamma^\mu u_R)$ \\
    $\mathcal{O}_{Hd} =
      (H^\dagger i\overleftrightarrow{D}_\mu H)
      (\bar d_R\gamma^\mu d_R)$ \\
    \hline
  \end{tabular}
  \caption{The four high-energy primary operators in the Warsaw basis.\protect\footnotemark}
  \label{tab:high-energy-primaries}
\end{table}
\footnotetext{$D_\mu H=\left(\partial_\mu-\tfrac{i}{2}g\,\sigma^a W^a_\mu-\tfrac{i}{2}g' B_\mu\right)H$. $\sigma^a$ are the Pauli matrices. $H^\dagger\overleftrightarrow{D}_\mu H\equiv H^\dagger D_\mu H-(D_\mu H)^\dagger H$.}

We first analyse the high-energy limit of the diboson and Higgs-strahlung processes, $q\bar q^{(\prime)}\to VV \; \textrm{and} \; Vh$, with $V=W^\pm,Z$.\footnote{Note that the loop-induced $gg\to Zh$ channel also admits energy-growing SMEFT corrections if we include flavour non-universal corrections or the Higgs--gluon operator. In particular, the top chromomagnetic dipole operator generates an amplitude proportional to $\hat{s}/\Lambda^2$ for $g_+g_-\to Z_Lh$. For the four light-quark currents considered in this work, however, the two contributing one-loop diagrams cancel out in the massless-quark limit~\cite{Rossia:2023hen}. We do not consider such effects, since Ref.~\cite{Rossia:2023hen} found that including $gg\to Zh$ has no significant effect on the bounds on the light-quark operators.}

In the high-energy limit, the dominant SMEFT correction is towards the production of the longitudinal polarisation modes of the gauge bosons~\cite{Franceschini:2017xkh, Banerjee:2018bio}. Using the Goldstone boson equivalence theorem, we can compute the leading high-energy amplitude by replacing each external longitudinal $W^\pm$ or $Z$ by the corresponding Goldstone boson, $G^\pm$ or $G^0$~\cite{Chanowitz:1985hj}. In this limit, the production of the longitudinal modes $W_L^+W_L^-$, $W_L^\pm Z_L$, $W_L^\pm h$ and $Z_L h$ reduces to the production of the different components of the Higgs doublet,
\begin{equation}
  H=\begin{pmatrix}G^+\\(v+h+iG^0)/\sqrt{2}\end{pmatrix}.
  \label{eq:higgs-doublet}
\end{equation}
The corresponding Goldstone modes are $G^+G^-$, $G^\pm G^0$, $G^\pm h$ and $G^0h$, respectively~\cite{Franceschini:2017xkh}.

\begin{figure}[!tbp]
\centering
\hspace{0.2cm}
  \begin{subfigure}[b]{0.4\textwidth}
  \centering
    \includegraphics[width=\textwidth]{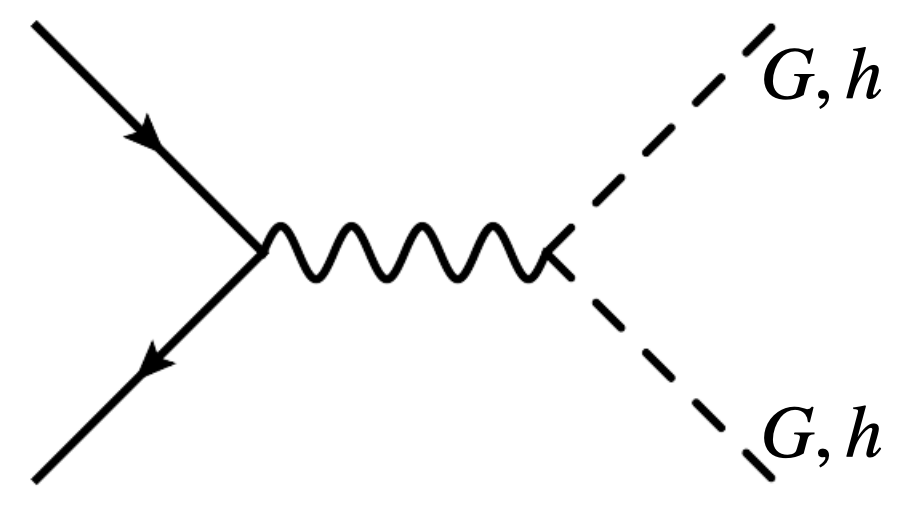}
    \caption{}
    \label{fig1:SM}
  \end{subfigure}
  \hfill
  \begin{subfigure}[b]{0.4\textwidth}
  \centering
    \includegraphics[width=0.65\textwidth]{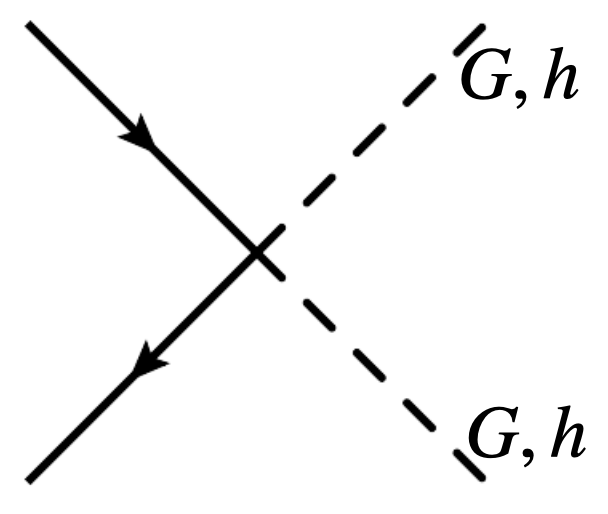}
    \caption{}
    \label{fig1:contact}
  \end{subfigure}
  \caption{Feynman diagrams that give rise to the leading high-energy contributions to the $q\bar{q}' \to GG,\,Gh$ processes (a) in the SM and (b) in the D6 SMEFT via contact interactions from the operators of Table~\ref{tab:high-energy-primaries}.}
  \label{fig:contact-propagator}
\end{figure}

We show in Fig.~\ref{fig:contact-propagator} that there is only one class of Feynman diagram in the SM  that contributes to $q\bar q^{(\prime)}\to GG,Gh$, where $G=G^\pm, G^0$ are the Goldstone bosons. As discussed in detail in Refs.~\cite{Franceschini:2017xkh, Banerjee:2018bio}, the dominant contribution to these amplitudes in the D6 SMEFT is via the $qqGG \; \textrm{and} \; qqGh$ contact vertices, see Fig.~\ref{fig1:contact}. The expression for the SM and SMEFT amplitudes is given by, 
\begin{equation}
  {\cal M}_{\rm SM+SMEFT}\ \sim\
  \frac{J_q\cdot(k_1-k_2)}{\hat{s}}\left(g_{\rm EW}^{2}+C \frac{\hat{s}}{\Lambda^2}\right)
  \label{eq:contact-scaling}
\end{equation}
where $\hat{s}$ is the squared invariant mass of the final state, we have denoted the quark current by $J_q^\mu$ and the outgoing scalar momenta by $k_1$ and $k_2$, $g_{\rm EW}^{2}$ stands for a product of electroweak couplings and $C$ denotes a linear combination of WCs. We see that the SMEFT correction grows with energy due to the  $\hat{s}/\Lambda^2$ factor that arises because of the absence of the $W$- or $Z$-propagator in the second diagram in Fig.~\ref{fig:contact-propagator}. In Table~\ref{tab:high-energy-primaries}, we list the four D6 operators in the Warsaw basis~\cite{Grzadkowski:2010es} that generate the contact terms, $qqGG \; \textrm{and} \; qqGh$, and thus contribute to the diagrams in Fig.~\ref{fig:contact-propagator}. Following Ref.~\cite{Franceschini:2017xkh}, we  call  the WCs of these four operators, the high-energy primaries. The four high-energy primaries define directions in the SMEFT space  that give dominant contributions to the above processes in the high-energy limit. 

\begin{figure}[!tbp]
\centering
\hspace{0.2cm}
  \begin{subfigure}[b]{0.45\textwidth}
  \centering
    \includegraphics[width=\textwidth]{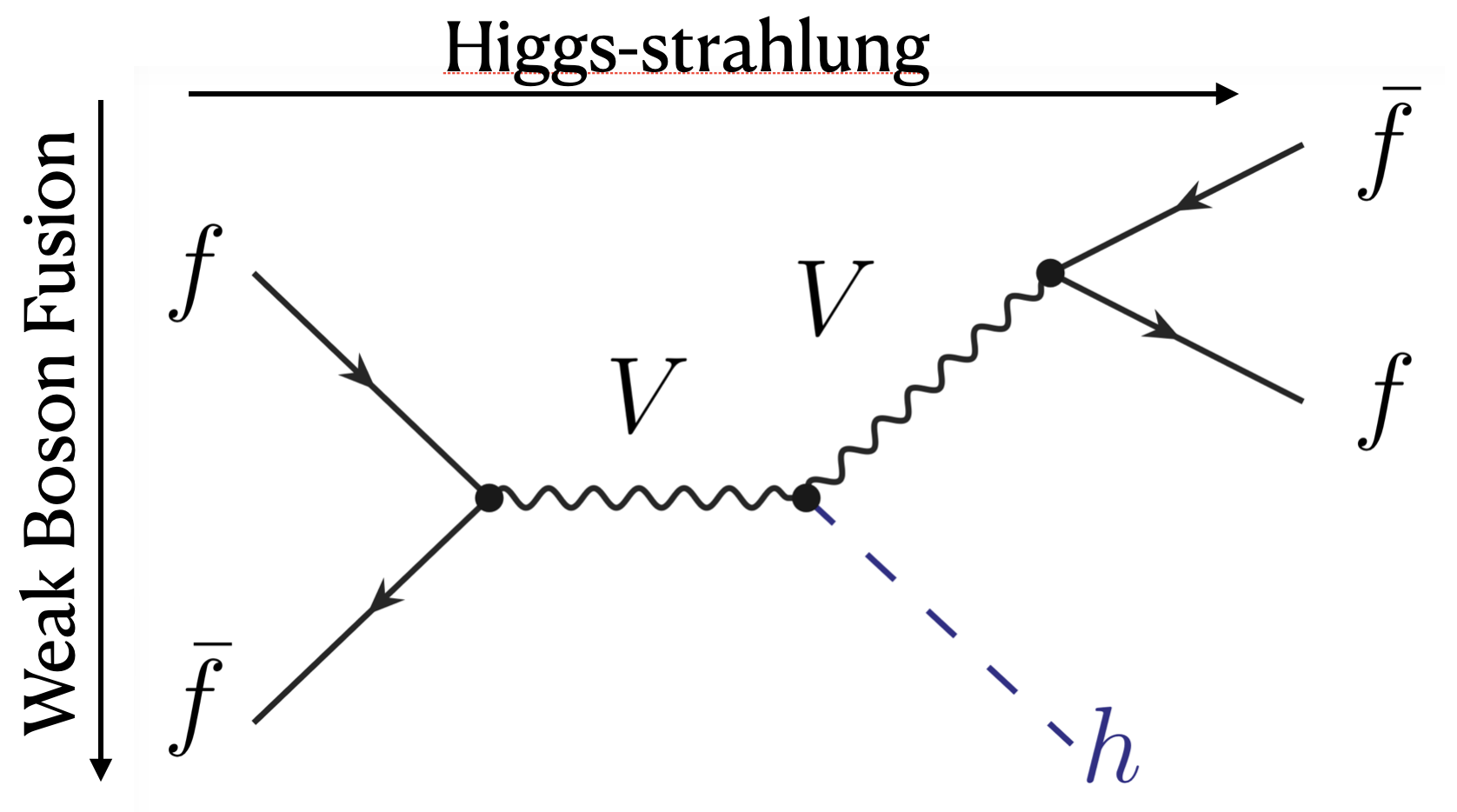}
    \caption{}
  \end{subfigure}
  \hfill
  \begin{subfigure}[b]{0.45\textwidth}
  \centering
    \includegraphics[width=\textwidth]{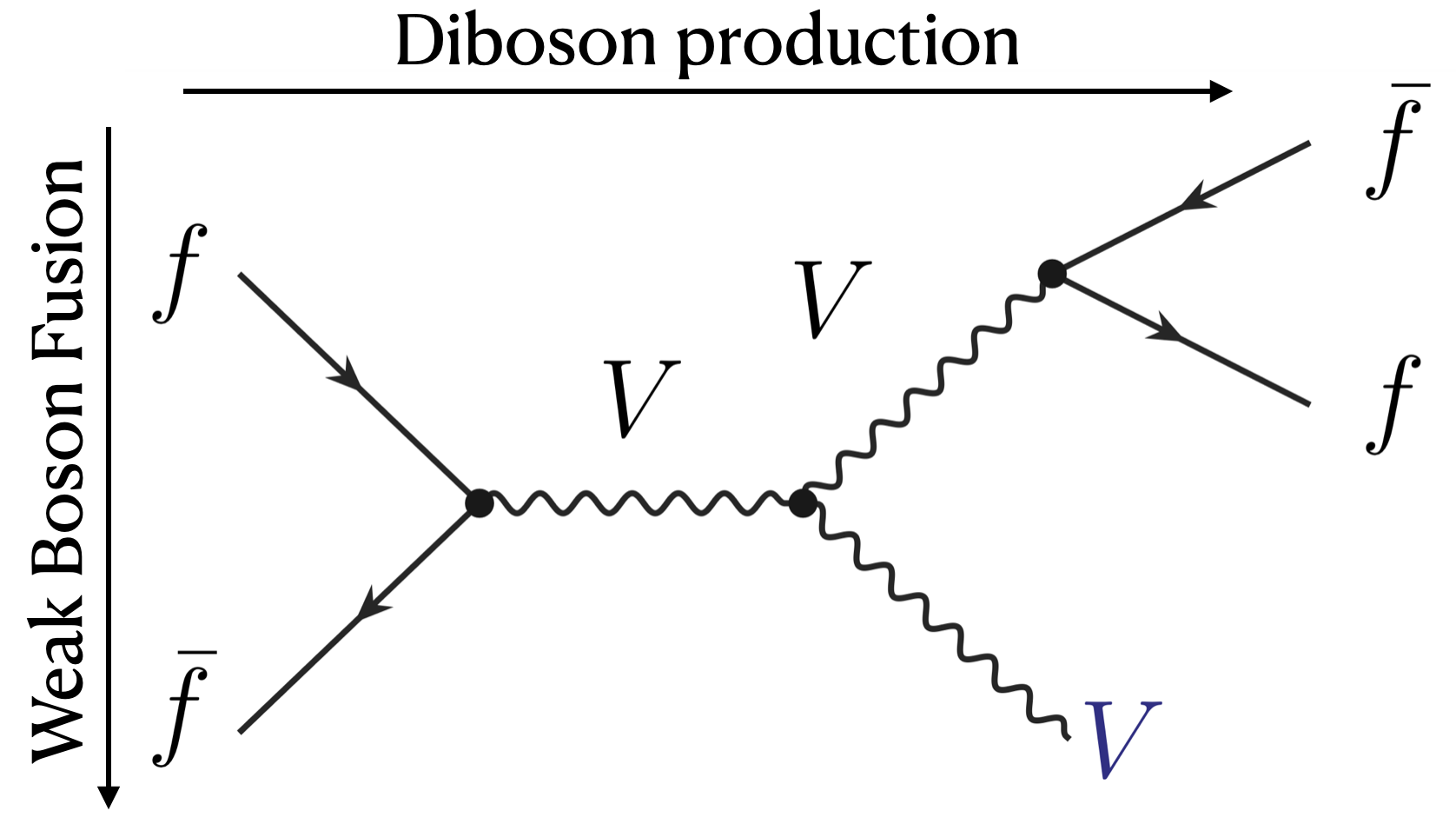}
    \caption{}
  \end{subfigure}
  \caption{Feynman diagrams illustrating how crossing symmetry relates (a) Higgs-strahlung and (b) $s$-channel contribution to diboson production to the corresponding WBF processes. The horizontal arrows in (a) indicate Higgs-strahlung process and in (b) the diboson production process, while the vertical arrows in both the panels indicate WBF.}
  \label{two}
\end{figure}

Let us now discuss the WBF processes, $pp \to hjj,\, Vjj$.  As shown in Fig.~\ref{two}, the Feynman diagrams for these processes are related to those of the Higgs-strahlung and diboson processes, $qq \to Vh \; \textrm{and} \; VV$ by crossing, \textit{i.e.} they have the same topology and a rotation of the former diagrams yields the latter. The contact interactions induced by the high-energy primaries thus appear in these processes too~\cite{Araz:2020zyh}. The invariant $\hat{s}$ for the Higgs-strahlung process becomes the space-like momentum transfer $t=(p_q-p_{q'})^2$ in the WBF process. The $qq\to qqh \; \textrm{and} \; qqV$ processes are thus enhanced in the high-energy bins relative to the low-energy ones by the factor $t/\Lambda^2$ and not $\hat{s}/\Lambda^2$ as in \eq{eq:contact-scaling}. As discussed in Ref.~\cite{Araz:2020zyh}, selecting  events with a large $p_T$ of the reconstructed Higgs boson preferentially samples this regime.

We shall therefore include only the 4 high-energy primary operators of Table~\ref{tab:high-energy-primaries} in our D6 Lagrangian,
\bea
\mathcal{L}_6=\sum_{i=1}^4 \frac{c_i}{\Lambda^2}\,\mathcal{O}_i.
\eea

\paragraph{Power Counting:}

The operators in Table~\ref{tab:high-energy-primaries} can be generated, for instance, by the exchange of  massive vector bosons. If these vector bosons have a mass $M$, and couple to the quark and the Higgs currents with couplings $g_q$ and $g_H$ respectively, we obtain the following parametric estimate for these WCs, 
\bea
 \label{pc}
 \frac{c_i}{\Lambda^2}\sim\frac{g_q g_H}{M^2}.
\eea
Only the ratio $c_i/\Lambda^2$ is measured. The estimate is used to determine up to what energy we should include events in our analysis. For instance, a bound ${c_i}/{\Lambda^2} <\alpha $ translates into a lower bound on the mass of the new particles, $M^2>g_H g_q/\alpha$. It is valid only if all the events used satisfy $\hat{s} < {g_H g_q}/\alpha$, \textit{i.e.} if their energy lies below the excluded mass. In this work, we assume $g_q\sim g_H\sim 1$.

\subsection{Contribution of the high-energy primaries to anomalous couplings}
\label{secanam}

We now present the contributions of the operators in Table~\ref{tab:high-energy-primaries} to anomalous coupling deviations involving $h, W$ and $Z$ bosons. This would be helpful in interpreting our results in the language of anomalous couplings often used in experimental studies. In particular, it will help us compare our bounds to those of the LEP $Z$-pole and diboson measurements. The full list of anomalous couplings that contribute in the high-energy limit to the processes identified in the previous subsection are given by the following Lagrangian,
\bea
\Delta {\cal L}_6&\supset& \delta g^W_{Q}\, (W^+_\mu \bar{u}_L \gamma^\mu d_L+h.c.) + g^h_{WQ}\,\frac{h}{v}(W^+_\mu \bar{u}_L \gamma^\mu d_L+h.c.) \nn\\ &+&\sum_q \delta g^Z_{q} Z_\mu \bar{q} \gamma^\mu q +\sum_q g^h_{Zq}\,\frac{h}{v}Z_\mu \bar{q} \gamma^\mu q +
 i g \, \delta g_1^Z c_{\theta_W} Z^\mu \left( W^{+\nu} \hat{W}^-_{\mu\nu}  - W^{-\nu} \hat{W}^+_{\mu\nu} \right)\nn\\&+& i g \left( \delta \kappa_Z c_{\theta_W} \hat{Z}^{\mu\nu} + \delta \kappa_\gamma s_{\theta_W} \hat{A}^{\mu\nu} \right) W^+_\mu W^-_\nu,
\label{anam}
\eea
where $q=u_L,d_L,u_R,d_R$ and $\hat V_{\mu\nu}=\partial_\mu V_\nu-\partial_\nu V_\mu$. Moreover, $g$ is the $SU(2)_L$ gauge coupling, $s_{\theta_W}$, $c_{\theta_W}$ and $t_{\theta_W}$ are the sine, cosine and tangent of the weak mixing angle, $v\simeq 246$~GeV is the Higgs vacuum expectation value, and $T_3^q$ and $Y_q$ are the third component of weak isospin and the hypercharge of the quark $q$, respectively. In addition to  the operators listed in Table~\ref{tab:high-energy-primaries}, there are two more operators in the Warsaw basis that contribute to the above  anomalous couplings. These are,
\bea
{\cal O}_{HWB}=  H^\dagger \sigma^a H W^a_{\mu\nu}B^{\mu\nu} \; \textrm{and} \;
{\cal O}_T= \frac{1}{2}
  \left(H^\dagger \overleftrightarrow{D}^{\mu} H\right)^2.
\eea
The contribution of these two operators and the high-energy primaries to the anomalous couplings of \eq{anam} is as follows,
\begin{equation}
\label{wilson}
\begin{aligned}
\delta g^W_Q
  &= \frac{g}{\sqrt{2}}\frac{v^2}{\Lambda^2}c_{Hq}^{(3)}
   + \frac{\delta m_Z^2}{m_Z^2}\frac{\sqrt{2}g\ctw^2}{4\stw^2},\\
g^h_{WQ}
  &= \sqrt{2}g\frac{v^2}{\Lambda^2}c_{Hq}^{(3)},\\
\delta g^Z_q
  &= -\frac{gY_q\stw}{\ctw^2}\frac{v^2}{\Lambda^2}c_{HWB}
     -\frac{g}{\ctw}\frac{v^2}{\Lambda^2}
      \left(
        |T_3^q|c_{Hq}^{(1)}-T_3^q c_{Hq}^{(3)}
        +\frac{\delta_{q,u_R}c_{Hu}+\delta_{q,d_R}c_{Hd}}{2}
      \right)\\
  &\quad
     +\frac{\delta m_Z^2}{m_Z^2}\frac{g}{2\ctw\stw^2}
      \left(T_3^q\ctw^2+Y_q\stw^2\right),\\
g^h_{Zq}
  &= -\frac{2g}{\ctw}\frac{v^2}{\Lambda^2}
      \left(
        |T_3^q|c_{Hq}^{(1)}-T_3^q c_{Hq}^{(3)}
        +\frac{\delta_{q,u_R}c_{Hu}+\delta_{q,d_R}c_{Hd}}{2}
      \right),\\
\delta g_1^Z
  &= \frac{1}{2\stw^2}\frac{\delta m_Z^2}{m_Z^2},\\
\delta\kappa_\gamma
  &= \frac{v^2}{\Lambda^2}\frac{c_{HWB}}{\ttw},\\
\delta\kappa_Z
  &= \frac{1}{2\stw^2}\frac{\delta m_Z^2}{m_Z^2}-\ttw\frac{v^2}{\Lambda^2} c_{HWB}
    ,\end{aligned}
\end{equation}
where $\delta_{q,u_R}$ ($\delta_{q,d_R}$) equals 1 for $q=u_R$ ($q=d_R$) and 0 otherwise. In the  equations above the term,
\bea
\frac{\delta m^2_Z}{m^2_Z}= \frac{v^2}{\Lambda^2}(2 \ttw c_{HWB}-c_T),
\eea
makes explicit the contribution to the shift in the input parameter, $m_Z$,  in the $(m_W, m_Z,\alpha_{em})$ input parameter scheme. 

Eliminating $c_{HWB}$ and $c_T$ from~\eq{wilson}, we obtain the four high-energy primaries in terms of anomalous couplings~\cite{Franceschini:2017xkh},
\bea
c_{Hq}^{(1)}\frac{v^2}{\Lambda^2}
 &=&-\frac{\ctw}{g}\left(\delta g^Z_{u_L}+\delta g^Z_{d_L}\right)
     +\frac{1}{3}\left(\stw^2\delta g_1^Z-\ttw^2\delta\kappa_\gamma\right),\nn\\
c_{Hq}^{(3)}\frac{v^2}{\Lambda^2}
 &=&\frac{\ctw}{g}\left(\delta g^Z_{u_L}-\delta g^Z_{d_L}\right)-\ctw^2\delta g_1^Z,\nn\\
c_{Hu}\frac{v^2}{\Lambda^2}
 &=&-\frac{2\ctw}{g}\delta g^Z_{u_R}
     +\frac{4}{3}\left(\stw^2\delta g_1^Z-\ttw^2\delta\kappa_\gamma\right),\nn\\
c_{Hd}\frac{v^2}{\Lambda^2}
 &=&-\frac{2\ctw}{g}\delta g^Z_{d_R}
     -\frac{2}{3}\left(\stw^2\delta g_1^Z-\ttw^2\delta\kappa_\gamma\right).
     \label{heanam}
\eea
An alternative way to arrive at the above linear combinations is to use the Lagrangian of~\eq{anam} and  then  identify the coefficients of the leading terms in the high-energy amplitudes of the $qq \to Vh \; \textrm{and} \; VV$ processes in the unitary gauge. 

We can use the LEP bounds on the anomalous couplings on the right-hand side of \eq{heanam} to constrain the high-energy primaries. We see that in general, the $Z$-pole measurements alone are not sufficient to constrain the high-energy primaries, as the TGCs, $\delta g_1^Z$ and $\delta \kappa_\gamma$, also appear on the right-hand side of \eq{heanam}; the LEP bounds on these TGCs are much weaker than $Z$-pole bounds. Consider, however, a UV scenario where  $c_{HWB}$ and $c_T$ are much smaller than the high-energy primaries. This can result in the TGCs---that get contributions only from $c_{HWB}$ and $c_T$---being much smaller than the anomalous $Z$-coupling deviations, $\delta g^Z_q$.  In such scenarios, it is possible to compare the sensitivity of the LEP $Z$-pole and high-energy LHC measurements using \eq{heanam}.

\subsection{Universal theories}
\label{universal}
We now study the special case of universal theories where new physics effects can be parametrised in terms of bosonic operators, see Ref.~\cite{Wells:2015uba}. 
A convenient framework to parametrise universal models is  in terms of the following operators of the SILH Lagrangian of Ref.~\cite{Giudice:2007fh}, in the normalisation of Ref.~\cite{Franceschini:2017xkh},
\begin{equation}
\begin{aligned}
\mathcal O_W &=
  \frac{ig}{2}
  \left(H^\dagger \sigma^a \overleftrightarrow{D}^{\mu} H\right)
  D^\nu W^a_{\mu\nu}, \\
\mathcal O_B &=
  \frac{ig'}{2}
  \left(H^\dagger \overleftrightarrow{D}^{\mu} H\right)
  \partial^\nu B_{\mu\nu}, \\
\mathcal O_{HW} &=
  ig (D^\mu H)^\dagger \sigma^a (D^\nu H) W^a_{\mu\nu}, \\
\mathcal O_{HB} &=
  ig' (D^\mu H)^\dagger (D^\nu H) B_{\mu\nu}, \\
\mathcal O_{2W} &=
  -\frac{1}{2}\left(D^\mu W^a_{\mu\nu}\right)^2, \\
\mathcal O_{2B} &=
  -\frac{1}{2}\left(\partial^\mu B_{\mu\nu}\right)^2 ,
\end{aligned}
\end{equation}
where $g'=g\,t_{\theta_W}$ is the $U(1)_Y$ gauge coupling. We can now express these operators in the Warsaw basis using the identities in Ref.~\cite{Elias-Miro:2013mua}. The expressions for the high-energy primaries are then given by,
\begin{align}
c_{Hq}^{(3)} &=
  \frac{g^2}{4}\left(c_W + c_{HW} - c_{2W}\right), \\
c_{Hq}^{(1)} &=
  \frac{g'^2}{12}\left(c_B + c_{HB} - c_{2B}\right), \\
c_{Hu} &=
  \frac{g'^2}{3}\left(c_B + c_{HB} - c_{2B}\right), \\
c_{Hd} &=
  -\frac{g'^2}{6}\left(c_B + c_{HB} - c_{2B}\right).
\end{align}
Only two linear combinations of the SILH coefficients enter these relations. Only two of the four  high-energy primaries are therefore independent in universal theories. Eliminating the two linear combinations from the above equations, we can derive   the following two correlations between the  high-energy primaries,
\begin{equation}
  c_{Hu}-4c_{Hq}^{(1)}=0, \qquad c_{Hd}+2c_{Hq}^{(1)}=0.
\end{equation}

We can choose any two linear combinations of high-energy primaries as the two independent directions, for instance $c_{Hq}^{(1)}\frac{v^2}{\Lambda^2}$ and $c_{Hq}^{(3)}\frac{v^2}{\Lambda^2}$ can be the two independent directions.  These can be written in terms of the oblique parameters $\hat S$, $W$ and $Y$ of Refs.~\cite{Peskin1, Peskin2, Barbieri:2004qk} and the TGCs of eq.~(\ref{wilson}), as follows~\cite{Franceschini:2017xkh},
\begin{equation}
\begin{aligned}
  c_{Hq}^{(3)}\frac{v^2}{\Lambda^2}
    &= -\ctw^2\,\delta g_1^Z-W,\\
  c_{Hq}^{(1)}\frac{v^2}{\Lambda^2}
    &= \frac{\ttw^2}{3}\left(\hat S-\delta\kappa_\gamma
       +\ctw^2\,\delta g_1^Z-Y\right).
\end{aligned}
\end{equation}

\section{Inputs to high-energy SMEFT fit}
\label{sec:inputs}

For our high-energy SMEFT fit, we combine the HL-LHC projections for the  diboson  processes, $pp \to W^+W^- \; \textrm{and} \; W^{\pm}Z$, the Higgs-strahlung channels, $pp \to Zh \; \textrm{and} \; W^{\pm}h$, and the WBF Higgs production process, $pp \to hjj$. For the processes $pp \to W^{\pm}Z, \ Zh,\;W^{\pm}h$ and $pp \to hjj$, we use the existing  projections obtained respectively in Refs.~\cite{Franceschini:2017xkh, Banerjee:2018bio, Banerjee:2019twi, Araz:2020zyh}.\footnote{The bin-wise data and $\chi^2$-distribution for Refs.~\cite{Banerjee:2018bio, Araz:2020zyh} were provided to us by private communication from the authors. Ref.~\cite{Grojean:2018Diboson} also carried out a combined analysis of the $W^+W^-$ and $W^{\pm}Z$ channels but we did not include their results in our fit because, unlike Refs.~\cite{Franceschini:2017xkh, Banerjee:2018bio, Banerjee:2019twi, Araz:2020zyh}, we did not have access to their bin-wise event estimates of expected events in the SM and SMEFT.} To make our discussion self-contained, we briefly discuss the details of the analyses carried out in these papers. For the $pp \to W^+W^-$ process, we have performed a dedicated collider analysis in this work that we describe in detail in the next section. The direction in EFT space that each of these processes probes, along with the binning variable and its range used in the respective analyses, is summarised in Table~\ref{tab:processes_summary}. 

\subsection{High-energy diboson process: $pp \to W^{\pm}Z$ channel}

For the process $pp \to W^{\pm}Z$, we follow the analysis performed in Ref.~\cite{Franceschini:2017xkh}. In particular, we use the bin-wise event yields provided in Table 6 of Ref.~\cite{Franceschini:2017xkh}. The analysis considered the fully leptonic decay channel, $W \to \ell\,\nu$ and $Z \to \ell^+\ell^-$, with $\ell = e,\,\mu$, as it is expected to be measured with better precision owing to accurate lepton reconstruction and small reducible backgrounds~\cite{Franceschini:2017xkh}. Note that the authors did not include $\ell = \tau$ which could also decay to $e, \mu$. Hence, the signal rates may have been underestimated.

The D6 effects that grow quadratically with energy at the SM-SMEFT interference level arise only in longitudinal modes. To improve sensitivity to new physics, the contribution from the longitudinal modes needs to be enhanced relative to the dominant transverse ones, which constitute the main background. This was achieved by exploiting the approximate radiation amplitude zero in $W^{\pm}Z$ production. At high energies, the transverse amplitudes remain suppressed at tree-level at scattering angles close to $\theta^* = \pi/2$, where $\theta^*$ is the scattering angle in the $W^{\pm}Z$ rest frame and the longitudinal amplitude dominates. However, this is a tree-level effect, and at next-to-leading order (NLO) in QCD, hard real radiation makes the suppression less prominent. To retain the suppression, the analysis imposed the cuts $|\cos\theta^*| < 0.5$ and $p_{T,\,W^{\pm}Z} < p_{T,\,V}/2$ where $p_{T,\,W^{\pm}Z} = |\Vec{p}_{T,\,W} + \Vec{p}_{T,\,Z}|$ and $p_{T,\,V} = \textrm{min}\{p_{T,\,W},\;p_{T,\,Z}\}$, thereby limiting the recoil of the boson pair against hard radiation. The analysis applied the lepton acceptance cuts $p_{T,\ell} > 30 $ GeV and $|\eta_{\ell}| < 2.4$. The opposite-sign, same-flavour lepton pair with invariant mass closest to $m_Z$ was assigned to the $Z$-boson, and the third charged lepton to the $W$-decay. Events were then binned in $p_{T,\,V}$ with the high-energy tail sensitive to the growing EFT effects; using the smaller transverse momentum suppressed configurations in which only one boson is hard and recoils against a jet.

As mentioned in Ref.~\cite{Franceschini:2017xkh}, in $W^{\pm}Z$ production, the longitudinal component accounted for only about $6\%$ of the total cross section, but its fraction increased to approximately $40\%$ for \(p_{T,V}>1\,\mathrm{TeV}\). However, for $W^+W^-$ production, the longitudinal fraction is $\sim 8\%$ even at high energies because the suppression of the transverse amplitudes in the central region is absent. This limits sensitivity to new physics and precise extraction of bounds on the new physics scale from $W^+W^-$ production. 

This process probed the EFT direction given by the SMEFT Wilson coefficient $c_{Hq}^{(3)}$.

\subsection{The boosted Higgs-strahlung process: $Zh$}

For the $pp \to Zh$ process, we follow the analysis performed in Ref.~\cite{Banerjee:2018bio} which considered the decay of the $Z$-boson to a pair of leptons, $Z \to \ell^+ \ell^-$ and the Higgs to a pair of $b$-quarks, $h \to b\bar{b}$. The $Z$-boson was reconstructed from two isolated, same-flavour leptons of opposite charge with an invariant mass in the range $70 \textrm{ GeV} < m_{\ell^+\ell^-} < 110 \; \textrm{GeV}$, transverse momentum $p_{T,\ell^+\ell^-} > 160$ GeV and separation $\Delta R_{\ell^+\ell^-} > 0.2$.

The analysis selected a boosted Higgs, which helped not only to probe the high-energy region where the EFT contribution grows relative to the SM, but also to suppress the large QCD background. Since the two $b$-quarks from a boosted Higgs are close together, their decay products were collected in a fat jet with large cone radius $R = 1.2$ and $p_T > 60$ GeV. The Higgs was reconstructed by identifying two $b$-tagged subjets inside this fat jet using mass-drop and filtering techniques, separated from the leptons by $\Delta R(b_i,\ell_j) > 0.4$, and requiring their combined mass to lie in the range $[95 \textrm{ GeV}, \; 155 \; \textrm{GeV}]$. The jet-substructure techniques together with the Higgs mass requirement suppressed the dominant $Zb\bar{b}$ and the gluon-induced $ZZ$ backgrounds, while requiring two $b$-tagged subjets reduced the $Z+\mathrm{jets}$ background.

In addition, demanding $\slashed{E}_T^{\rm miss} < 30$ GeV rejected the $t\bar{t}$ background almost entirely. The analysis then used a boosted decision tree (BDT) to further distinguish the $Zh$ signal from the dominant $Zb\bar{b}$ background, which performed better than a tighter cut-based selection with $80 < m_{\ell^+\ell^-} < 100$ GeV, $115 < m_h < 135$ GeV and $p_T > 200$ GeV for the reconstructed $Z$ and Higgs bosons. At high energies, the longitudinal $Z$-mode naturally dominates, so the analysis did not use a dedicated cut to select the longitudinal contribution. The direction in the space of the four high-energy primaries that this process probed at the SM-SMEFT interference level is given in Table~\ref{tab:processes_summary}.

\subsection{The boosted Higgs-strahlung process: $W^{\pm}h$}

In Ref.~\cite{Banerjee:2019twi} an analysis for the $pp \to W^{\pm}h$ process was performed in the decay channel, $W \to \ell\,\nu_{\ell}$ and $ h \to b \bar{b}$. The Higgs boson was reconstructed using jet-substructure techniques. The analysis required one isolated charged lepton and a fat jet containing two $b$-tagged subjets from the boosted Higgs decay in the final state. Requiring the lepton-neutrino invariant mass to lie close to the $W$-boson mass gave two possible solutions for the longitudinal component of the neutrino momentum, $p_{z,\nu}$. Events with real $p_{z,\nu}$ solutions were selected and two invariant masses of the $Wh$ system, $m_{\mathrm{fatjet}\,\ell\nu_{1,2}}$ were reconstructed, one for each solution. The requirement that both invariant masses satisfy $m_{\mathrm{fatjet}\,\ell\nu_{1,2}}>500\,\textrm{GeV}$ was used to select the high-energy region with enhanced EFT sensitivity, and finally the average of the two solutions was taken. 

The main backgrounds for this process included $Wb\bar{b}$, $t\bar{t}$ with fully leptonic and semi-leptonic decays, $W+$jets and $Z+$jets, where $Z \to \ell^+\ell^-$. The requirement of exactly one charged lepton in the final state, together with the cuts $p_{T,\mathrm{fatjet}}>150$ GeV to select a boosted Higgs and a reconstructed Higgs mass in the range $95 - 155$ GeV reduced these backgrounds. The analysis also implemented a cut on the separation between each $b$-tagged subjet and the charged lepton, $\Delta R(b_i, \,\ell) > 0.4$ before applying a BDT to further suppress these backgrounds. This process probed the same EFT direction as the $W^{\pm}Z$ production process, \textit{i.e.}, the SMEFT Wilson coefficient $c_{Hq}^{(3)}$.

\subsection{Higgs production via WBF process}
For Higgs production via WBF, we follow the analysis performed in Ref.~\cite{Araz:2020zyh}. The study considered the channels $h \to \gamma\gamma$ and $h \to \tau^+ \tau^-$, including fully hadronic, semi-leptonic, and fully leptonic decays of $\tau$. The selection of di-tau channel required the cuts $m_{jj}>500$ GeV, $|\Delta\eta_{jj}|>2.5$, and a di-tau collinear mass $m_{\tau\tau}^{\mathrm{col}}<300$ GeV. Despite its small branching ratio, Higgs decay to di-photons provides a clean channel that can be isolated from the background. The di-photon selection required $m_{jj} > 550$ GeV, $|\Delta \eta_{jj}| > 1.5$, a $b$-jet veto and a di-photon invariant mass within $m_{\gamma\gamma} =125 \pm 3$ GeV.  The analysis used a neural network (NN) to separate the SM WBF Higgs signal from the other backgrounds; see Ref.~\cite{Araz:2020zyh} for details. Events were binned in the transverse momentum of the Higgs boson, $p_T^h$, since the EFT effects grow relative to the SM contribution in the high-energy bins.  The direction in the space of the four high-energy primaries probed by this process at the SM-SMEFT interference level is given in Table~\ref{tab:processes_summary}. 
\begin{table}[t]
    \centering
    \renewcommand{\arraystretch}{1.6} % Row height
    \resizebox{\linewidth}{!}{%
    \begin{tabular}{c|c|c|c|c}
    Process & Binning variable & EFT direction & Range (GeV) & Reference \\
    \hline
    \hline
    $pp \to W^{\pm}Z$
    & $p_{T,V}%=\min\{p_{T,W},\,p_{T,Z}\}
    $
    & $c_{Hq}^{(3)}$
    & $[100,\;1200]$
    & \cite{Franceschini:2017xkh} \\
    \hline
    $pp \to Zh$
    & $M_{Zh}$
    & $c_{Hq}^{(3)}-0.14\,c_{Hq}^{(1)}
       +0.23\,c_{Hu}-0.08\,c_{Hd}$
    & $[200,\;2100]$ & \cite{Banerjee:2018bio}\\
    \hline
    $pp \to W^{\pm}h$ & $M_{Wh}$ & $c_{Hq}^{(3)}$ & $[500,\;3000]$ & \cite{Banerjee:2019twi} \\
    \hline
    $pp \to hjj$ & $p_T^h$ &$c_{Hq}^{(3)}-0.03\,c_{Hq}^{(1)}
       +0.07\,c_{Hu}-0.02\,c_{Hd}$ & $[100, \;450]$ & \cite{Araz:2020zyh}\\
    \hline 
    $pp \to W^+W^-$ & $m_{\ell^+\ell^-}$ & $c^{(3)}_{Hq}+0.32\,c^{(1)}_{Hq} + 0.25\, c_{Hu} - 0.07\, c_{Hd}$ & $[400,\;1200]$ & This work \\
    \hline    
    \end{tabular}%
    }
    \caption{Left to right: processes included in the fit, binning variables used, EFT directions probed at high energies in the space of the WCs of Table~\ref{tab:high-energy-primaries}, the kinematic range (in GeV), and the corresponding references.}
    \label{tab:processes_summary}
\end{table}

\section{Collider analysis of $pp \to W^+W^-$ process}
\label{sec:WWanalysis}

At high energies, $pp\to W^+W^-$ probes a combination of the four high-energy primaries that is different from those accessed by $W^{\pm}h$, $Zh$, $W^{\pm}Z$ and the WBF Higgs production~\cite{Banerjee:2018bio, Banerjee:2019twi, Araz:2020zyh, Franceschini:2017xkh, Banerjee:2024ww}. In this paper, we study the fully leptonic final state, $W^+W^-\to \ell^+\nu\,\ell^-\bar\nu$ $(\ell = e, \mu, \tau)$, and retain only different-flavour (DF) $e\mu$ events with at most one reconstructed jet.\footnote{Only the leptonic decays of the $\tau$-leptons leading to this final state are retained.} This criterion removes most of the Drell-Yan background, which we ignore, and, together with a $b$-jet veto, substantially reduces the top-quark backgrounds, at the cost of some signal acceptance.
\paragraph{Event generation:}

We generate $q\bar q\to W^+W^-$ events at NLO in QCD using \textsc{MadGraph5\_aMC@NLO}~\cite{Alwall:2014hca} with the NNPDF2.3 NLO~\cite{Ball:2012cx} parton distribution functions. The SMEFT contributions are implemented through the UFO model used in Ref.~\cite{Banerjee:2019twi}. The other dominant backgrounds, $t\bar{t} \; \textrm{and} \; tW$, are also generated at NLO in QCD. The $W$ bosons are decayed leptonically with \textsc{MadSpin}~\cite{Artoisenet:2012st}, which retains the spin correlations of the decay products. For $W^+W^-$, the renormalisation and factorisation scales are fixed to $\mu_R=\mu_F=m_W$ following Ref.~\cite{Banerjee:2024ww}. For the top-quark samples, we choose the default dynamical scale, $\mu_R=\mu_F=H_T/2$, where $H_T = \sum_{i}\sqrt{m_i^2 + p_{T,i}^2}$ is the scalar sum of the transverse masses and $i$ runs over the final-state particles in the hard process. The NLO events are matched to the \textsc{Pythia8}~\cite{Sjostrand:2014zea} parton shower using the MC@NLO method~\cite{Frixione:2002ik}. \textsc{Pythia8} also handles hadronisation. 

To populate the high-energy tails of various distributions effectively, we apply a generation-level cut $m_{W^+W^-}>250$~GeV. This does not bias the signal region defined below. For \textit{massless} final-state momenta, $(p_{\ell_1}+p_{\ell_2}+p_{\nu_1}+p_{\nu_2})^2\geq(p_{\ell_1}+p_{\ell_2})^2$, so $m_{\ell^+\ell^-}\leq m_{W^+W^-}$ for every event. The impact of final-state radiation will only lower $m_{\ell^+\ell^-}$ further. Every event with $m_{\ell^+\ell^-}>400$~GeV should therefore lie comfortably within the generated phase space. For the validation against CMS in the low-$m_{\ell^+\ell^-}$ region, discussed below, we use a separate SM sample generated without $m_{W^+W^-}>250$~GeV cut. 

The NLO samples contain a fraction of negative-weight events, which arise from the MC@NLO matching. Thus, all yields are obtained by summing the event weights rather than counting events. We normalise the weights $w^X_k$ of each sample $X$ such that their mean over the sample equals its total cross-section, $\sigma^X$. The number of events from sample $X$ in the $i$-th bin is obtained as

\begin{equation}
N^X_i = \mathcal{L}\,\kappa_\ell\,\kappa_{n_j}\,(1.2)^{-n_e}\,
\frac{1}{N^X_{\rm ev}}\sum_{k\in i} w_k^X ,
\label{eq:Nev}
\end{equation}
where $N^X_{\rm ev}$ is the number of analysed events of the sample, including those that fail the selection, the sum runs over the events that pass all analysis-level cuts and fall in bin $i$, $\mathcal{L}$ is the integrated luminosity (3~ab$^{-1}$ in our case) and the correction factors $\kappa_\ell$, $\kappa_{n_j}$ and $(1.2)^{-n_e}$, with $n_e$ being the number of electrons in the final state, are described below.  For a sample with only positive weights, eq.~(\ref{eq:Nev}) reduces to $\sigma^X\mathcal{L}$ times the (weighted) fraction of events in bin $i$. With negative weights, the signed sum ensures that the positive and negative contributions are accounted for correctly.

\paragraph{Object reconstruction:}
Our object definitions follow from the CMS $W^+W^-$ paper~\cite{CMS:2020mxy} and Ref.~\cite{Banerjee:2024ww}. Electrons (muons) must satisfy $p_T>10$~GeV and $|\eta|<2.5$ ($2.4$). We further exclude electrons in the barrel-endcap transition region $1.479<|\eta|<1.566$. A lepton is considered isolated if the scalar $p_T$ sum of all other visible final-state particles within $\Delta R<0.3$ ($0.4$) of the electron (muon) is below $6\%$ ($15\%$) of its $p_T$. Photons with $p_T>10$~GeV and $|\eta|<2.5$ are considered isolated particles if the corresponding sum within $\Delta R<0.3$ is below $10\%$ of their $p_T$. All other visible particles, including non-isolated leptons and photons, are clustered into jets with the anti-$k_t$ algorithm~\cite{Cacciari:2008gp} with $R=0.4$, using \textsc{FastJet}~\cite{Cacciari:2011ma}.

To emulate a realistic analysis, we smear the jet transverse momenta with a Gaussian of relative width
\begin{equation}
\frac{\sigma(p_T)}{p_T} = a + \frac{b}{(p_T/\text{GeV})^{c}},
\end{equation}
with $a \simeq 0.023$, $b \simeq 1.244$ and $c \simeq 0.617$, obtained from a fit to the CMS jet energy resolution~\cite{Khachatryan:2016kdb}. Jets that lie within $\Delta R<0.4$ of an isolated lepton are removed from the list. Finally, only light jets with $p_T>30$ GeV and $|\eta|<4.7$ are retained. A jet with $p_T>20$~GeV and $|\eta|<2.4$ is initially considered a $b$-jet candidate if a $B$ hadron lies within $\Delta R<0.2$ of its axis. We use a $b$-tagging efficiency of $88\%$~\cite{CMS:2020mxy}, and mistag rates of $42\%$ for charm jets and $15\%$ for light-flavour jets, provided by a CMS analyser of Ref.~\cite{CMS:2020mxy}. The missing transverse momentum, $\vec p_T^{\,\rm miss}$, is the vector sum of the neutrino momenta.
Following Ref.~\cite{CMS:2020mxy}, we also use
\begin{equation}
p_T^{\rm miss,proj}=
\begin{cases}
|\vec p_T^{\,\rm miss}|\,\sin\Delta\phi_{\rm min}, & \Delta\phi_{\rm min}<\pi/2,\\
|\vec p_T^{\,\rm miss}|, & \Delta\phi_{\rm min}\geq\pi/2,
\end{cases}
\end{equation}
where $\Delta\phi_{\rm min}$ is the azimuthal separation between $\vec p_T^{\,\rm miss}$ and the closer of the two leptons.

\paragraph{Validation against CMS:}

Before studying the effects of the high-energy bins, we validate our simulation against the CMS measurement at 13 TeV and $\mathcal{L}=35.9~\text{fb}^{-1}$~\cite{CMS:2020mxy}, using the DF selection in Table~\ref{tab:WWcuts}. Our fast simulation does not include detector-level lepton identification or pileup. We correct for these differences with factors provided internally by CMS~\cite{CMS:2020mxy}. The lepton factor $\kappa_\ell=0.6$ for $e\mu$ is the ratio of the CMS selection efficiency to ours after employing the $b$-veto, computed with weighted events. The jet-multiplicity factors, $\kappa_{n_j}=0.87$, $1.37$ and $1.75$ for $0$, $1$ and $\geq2$ jets, mostly account for pileup jets that are not included in our simulation. An additional factor of $1/1.2$ per electron accounts for the lower electron identification efficiency. Table~\ref{tab:WWvalid} compares the resulting $e\mu$ yields with CMS. For the SM $W^+W^-$ process, we agree with the CMS central value to within $\sim 2\%$ in the $0$-jet bin, while in the $1$-jet bin our yield is $\sim 32\%$ higher. These are the two bins used in our fit. We do not use the $\geq2$-jet bin, where the top-quark background is larger and the yields depend more strongly on the modelling of jets and pileup. The top-quark background ($t\bar t+tW$) is underestimated by $\sim 32\%$ in the $0$-jet bin and overestimated by $\sim 17\%$ in the $1$-jet bin. After employing the high-energy cuts, we include it in the SM prediction, where it enters the fit only through the uncertainties, as discussed in Sec.~\ref{sec:results}.

\paragraph{High-energy selection:}

To isolate the energy-growing SMEFT signal, we add the following two cuts to the $0$- and $1$-jet DF selection:

\begin{equation}
m_{\ell^+\ell^-}>400~\text{GeV},\qquad |\Delta\eta_{\ell^+\ell^-}|<1.0 .
\end{equation}

The first cut ensures $\hat s\gg m_W^2$, where the longitudinal amplitudes, and with them the high-energy primaries, dominate the EFT contribution~\cite{Chanowitz:1985hj, Franceschini:2017xkh}. The second one uses
the different angular behaviour of the SM and SMEFT pieces~\cite{Panico:2017frx}. At high energies, the SM amplitude is dominated by transverse $W$ pairs produced through $t$- and $u$-channel quark exchange diagrams, which peaks in the forward region. The interference term arises from longitudinal $W$ pairs and is concentrated centrally. Since $|\Delta\eta_{\ell^+\ell^-}|$ tracks the scattering angle of the two $W$ bosons, the cut enhances $S/\sqrt{B}$ in every $m_{\ell^+\ell^-}$ bin. The full list of selection cuts is summarised in Table~\ref{tab:WWcuts}.

We bin the surviving events in $m_{\ell^+\ell^-}$ between $400$ and $1200$~GeV, separately in the $0$- and $1$-jet categories, using $7$ bins with edges at $400$, $475$, $550$, $625$, $700$, $800$, $1000$ and $1200$~GeV. We discard events with $m_{\ell^+\ell^-}>1200$~GeV. The bins are wider at high $m_{\ell^+\ell^-}$, where the event rate falls. Leaving out the region above $1200$~GeV, where the SMEFT effects are largest, makes our bounds conservative. It also keeps the fit safe from the regime where the Monte Carlo statistics are poorest and where the quadratic SMEFT terms, and hence the question of EFT validity, become most important.

\paragraph{SMEFT samples:} We generate SMEFT  samples for different values of the WCs of the operators in Table~\ref{tab:high-energy-primaries}. The events are again binned in the dilepton invariant mass, $m_{\ell^+\ell^-}$ with the bin edges defined above. This allows us to probe the differential energy distribution of the process and provides access to the high-energy tail used to put bounds on the high-energy primaries. The number of events in the $i$-th bin can be written as,
\begin{equation}
N_i(\vec p) = N^{\rm SM}_i + \sum_{a=1}^{4} p_a\,N^{{\rm int},a}_i + \sum_{a\leq b} p_a\,p_b\,N^{{\rm sq},ab}_i ,
\label{eq:NEFT}
\end{equation}
where $\vec p=(p_1,\dots,p_4)$ denotes the four WCs of Table~\ref{tab:high-energy-primaries}, $N^{{\rm int},a}_i$ and $N^{{\rm sq},ab}_i$ are the interference and squared SMEFT contributions per unit coupling. We estimate the values of  $N^{{\rm int},a}_i \; \textrm{and} \; N^{{\rm sq},ab}_i$ by generating samples for multiple choices of  $\vec p$. A  simple change of basis from $\vec{p}= (c_{Hq}^{(3)}, c_{Hq}^{(1)}, c_{Hu}, c_{Hd})$ to  $\vec{p}= (c_{Hq}^{(3)}-c_{Hq}^{(1)},c_{Hq}^{(3)}+c_{Hq}^{(1)}, c_{Hu}, c_{Hd})$ allows us to take $N^{{\rm sq},ab}_i=0$ for $a\neq b$. This is because with this transformation, each $p_a$ now controls the high-energy amplitude of a different initial state, $u_L$, $u_R$, $d_L$ or $d_R$, and amplitudes with different initial quark flavours or helicities do not interfere, see \eq{wilson}. Using our estimated values of $N^{{\rm int},a}_i$ we obtain the direction  that is probed by this process  at the SM-SMEFT interference level. This is presented  in Table~\ref{tab:processes_summary}.

\paragraph{Monte Carlo uncertainties:} The finite size of the samples gives rise to a Monte Carlo statistical uncertainty on each yield~\cite{Barlow:1993dm}. Since our samples differ in cross-section, number of events and weight distribution, we assign each event $k$ of sample $X$ the number of expected events it represents,
\begin{equation}
\omega^X_k = \frac{\mathcal{L}\,\kappa_\ell\,\kappa_{n_j}\,(1.2)^{-n_e}}{N^X_{\rm ev}}\;w^X_k ,
\label{eq:omega}
\end{equation}
so that $N^X_i=\sum_{k\in i}\omega^X_k$, as in eq.~(\ref{eq:Nev}). For independently generated events, the variance of this sum is
\begin{equation}
\left(\delta^{{\rm MC},X}_i\right)^2 = \sum_{k\in i}\left(\omega^X_k\right)^2 ,
\label{eq:dMC}
\end{equation}
which reduces to $(N^X_i)^2/n_i$ for $n_i$ events of equal weight. For MC@NLO samples, whose events carry weights of equal magnitude but either sign, it then becomes $(N^X_i)^2/[n_i(1-2f_i)^2]$, where $f_i$ is the fraction of negative-weight events in bin $i$. Thus, for a given number of events, negative weights increase the relative Monte Carlo uncertainty~\cite{Frederix:2020trv}. A sample with fewer generated events assigns each event a larger $\omega^X_k$. This leads to a larger uncertainty. The SM prediction is the sum over the SM samples, $N^{\rm SM}_i=\sum_X N^X_i$ for $X=q\bar q\to W^+W^-$ and the top-quark processes, and since these samples are generated independently with different random seeds, their Monte Carlo variances add, $(\delta^{\rm MC}_i)^2=\sum_X(\delta^{{\rm MC},X}_i)^2$.

\begin{table}[t]
\centering
\begin{tabular}{lcc}
\hline
Cut & Validation (CMS) & High-energy region \\
\hline
Isolated leptons & exactly two, opposite sign, $e\mu$ & exactly two, opposite sign, $e\mu$ \\
$p_T^{\ell_1}$, $p_T^{\ell_2}$ [GeV] & $>25$, $>20$ & $>25$, $>20$ \\
$m_{\ell^+\ell^-}$ [GeV] & $>20$ & $>400$ \\
$p_T^{\ell^+\ell^-}$ [GeV] & $>30$ & $>30$ \\
$p_T^{\rm miss}$ [GeV] & $>20$ & $>20$ \\
$p_T^{\rm miss,proj}$ [GeV] & $>20$ & $>20$ \\
$N_{\rm jets}$ ($p_T>30$~GeV, $|\eta|<4.7$) & $0,\,1$ & $0,\,1$ \\
$N_{b\text{-jets}}$ & $0$ & $0$ \\
$|\Delta\eta_{\ell^+\ell^-}|$ & -- & $<1.0$ \\
\hline
\end{tabular}
\caption{Event selection for the validation against CMS~\cite{CMS:2020mxy} and for the high-energy signal region.}
\label{tab:WWcuts}
\end{table}

\begin{table}[t]
\centering
\begin{tabular}{lcc}
\hline
$e\mu$ final state & $0$-jet & $1$-jet \\
\hline
$W^+W^-$ [CMS] & $6430\pm250$ & $2530\pm140$ \\
$W^+W^-$ [this work] & $6302$ & $3342$ \\
$t\bar t+tW$ [CMS] & $2110\pm110$ & $5000\pm120$ \\
$t\bar t+tW$ [this work] & $1426$ & $5858$ \\
\hline
\end{tabular}
\caption{Expected $e\mu$ yields at 13 TeV and $\mathcal{L}=35.9~\text{fb}^{-1}$ compared with CMS~\cite{CMS:2020mxy}.}
\label{tab:WWvalid}
\end{table}

\section{Results and discussion}
\label{sec:results}

In this section, we present the sensitivity estimates for the four high-energy primaries and the final bounds from a combined high-energy fit of the $W^+W^-,\, Zh,\, W^{\pm}h,\, W^{\pm}Z$ and WBF $hjj$ channels. For each channel, the events have been binned in a kinematic variable that can probe the effect of the high-energy primaries at the tails. These kinematic variables are shown in Table~\ref{tab:processes_summary}.  We define $\chi^2_k$, the $\chi^2$ contribution from the $k$-th process, as follows,
\begin{equation}
\chi_k^2(\vec p) = \sum_{i} \frac{\left[N_{i,k}(\vec p)-N^{\rm SM}_{i,k}\right]^2}{\sigma_{i,k}^2}, \qquad
\sigma_{i,k}^2 = N^{\rm SM}_{i,k} + \left(\delta^{\rm MC}_{i,k}\right)^2 + \left(\epsilon\,N^{\rm SM}_{i,k}\right)^2,
\label{eq:chi2}
\end{equation}
where   $\vec p=(p_1,\dots,p_4)$ again denotes the four couplings of Table~\ref{tab:high-energy-primaries}, $i$ runs over all bins of the kinematic distribution used in the fit,  and $\epsilon=5\%$ is a flat systematic uncertainty. Dropping the index $k$, $N^{\rm SM}_i$ is the expected SM yield in bin $i$, summed over all SM processes, and $N_i(\vec p)$ is the SM+SMEFT prediction.

The backgrounds carry no SMEFT dependence and they cancel in the numerator, together with the SM yield of the signal process. The backgrounds enter only through the denominator, which collects three independent uncertainties, added in quadrature: the statistical uncertainty of the measurement, $\sqrt{N^{\rm SM}_i}$, which counts events from all SM processes; the Monte Carlo uncertainty of eq.~(\ref{eq:dMC}), summed in quadrature over the SM samples; and the flat systematic uncertainty. The Monte Carlo uncertainty is computed only for the $W^+W^-$ bins in the present work. The uncertainties are evaluated on the SM prediction alone.

\paragraph{Bounds on four-dimensional space:} To obtain the combined bounds we sum over the $\chi^2$ contributions from each of the processes,
\bea
\chi^2_{\rm comb.}(\vec{p})= \sum_k \chi^2_k(\vec{p}).
\eea

\begin{figure}[t]
    \centering
    \includegraphics[width=0.7\textwidth]{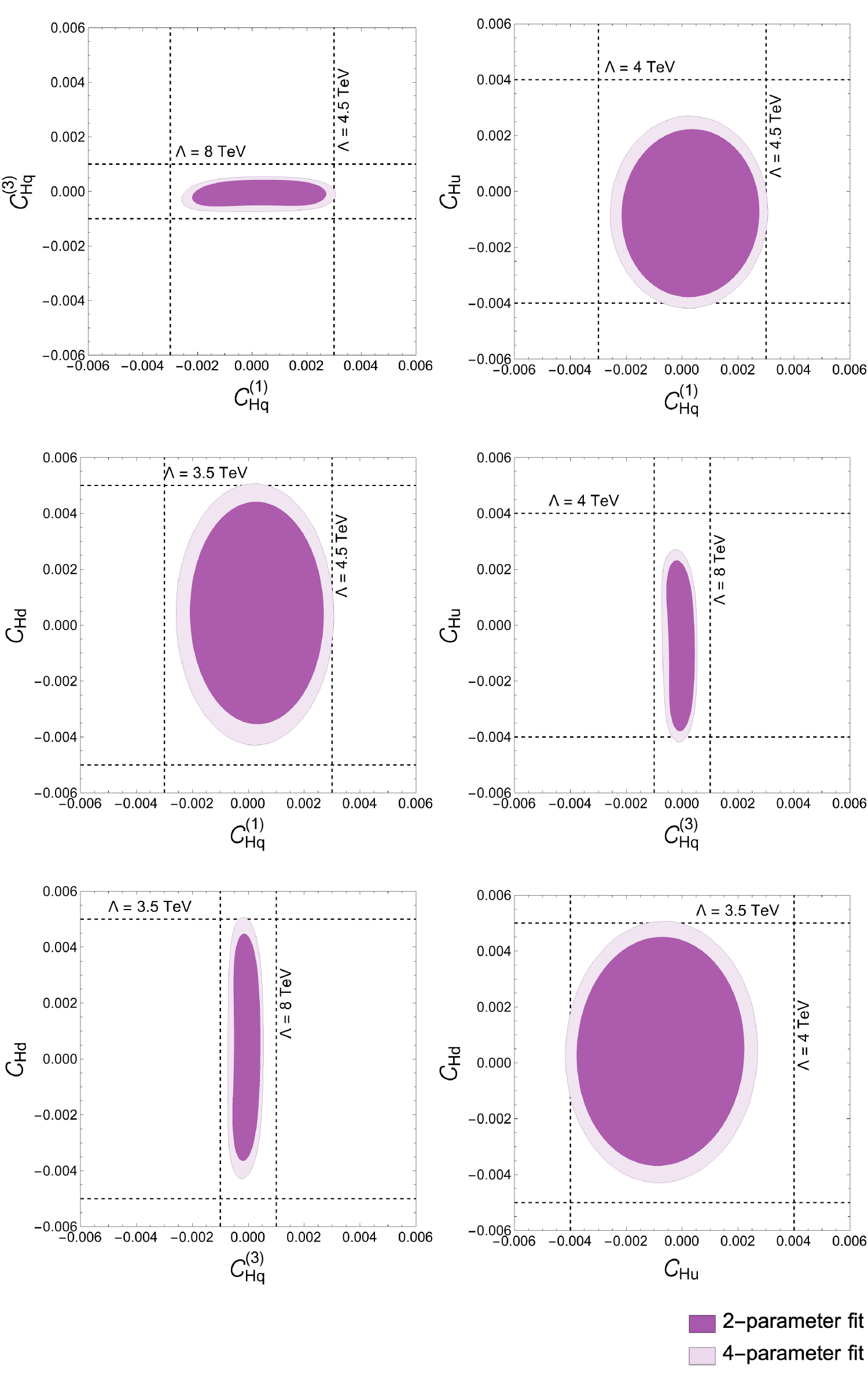}
    \caption{95\% C.L. allowed regions for the WCs of the SMEFT operators listed in Table~\ref{tab:high-energy-primaries}, obtained from a combined high-energy fit with $\mathcal{L}=3 \; \textrm{ab}^{-1}$. Here, $\mathcal{C}_i = c_i \frac{v^2}{\Lambda^2}$. The light-shaded regions show the projections of the four-dimensional region $\Delta\chi^2_{\rm comb.}<9.49$, profiling over the other two couplings. The dark-shaded regions show the constraints from a 2-parameter fit, $\Delta\chi^2_{\rm comb.}<5.99$, with the other two couplings set to zero. The dashed lines in each panel show the NP scale evaluated using \eq{pc} with $g_q=g_H=1$.}
    \label{fig:combined-fit}
\end{figure}

We then determine the joint $95\%$ C.L.\ region in the four-dimensional space numerically, as the set of points with $\Delta\chi^2_{\mathrm{comb.}} < 9.49$, the $95\%$ quantile of a chi-squared distribution with four degrees of freedom~\cite{Wilks:1938dza}.  In Fig.~\ref{fig:combined-fit}, we show, in light purple,   the projections of this four-dimensional region  onto all the six  possible two-dimensional planes of  pairs of WCs, with the other two couplings profiled. We also show, in the darker shade of purple,   the bounds obtained if the other two WCs are put to zero. We see that the bounds are especially strong in the $c^{(3)}_{Hq}$ direction. This is because all the processes included in the fit probe SMEFT directions that are approximately aligned to this direction, see Table~\ref{tab:processes_summary}. The dashed lines show the value of the new physics scale evaluated using our power counting estimate in \eq{pc} with $g_H=g_q=1$. We see that the bounds correspond to new physics scales of 3.5 -- 8~TeV, depending on the SMEFT direction being probed.

\begin{figure}[t]
    \centering
    \includegraphics[width=0.8\textwidth]{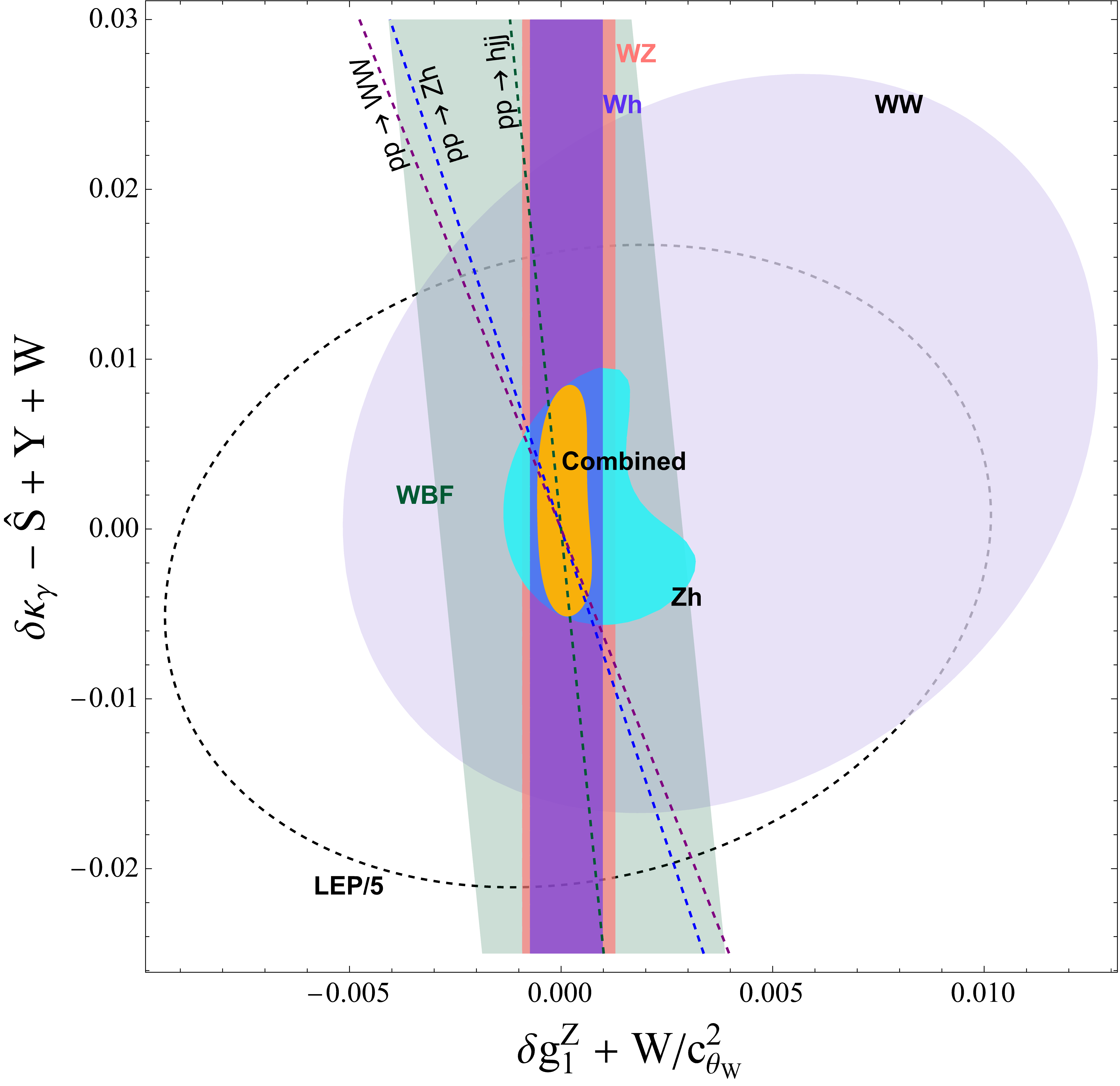}
    \caption{$95\%$ C.L. allowed regions ($\Delta\chi^2<5.99$) for universal models in the $(\delta\kappa_\gamma-\hat S + Y + W)$ versus $(\delta g_1^Z + W/c_{\theta_W}^2)$ plane for the individual processes and their combined fit. The LEP allowed region from diboson production~\cite{LEPTGC:2003Combined} has been rescaled by a factor of $1/5$ in both directions for comparison. The coloured dashed lines indicate the approximate flat directions in this plane of EFT couplings that cannot be probed at the interference level by the different processes.} 
    \label{fig:universal}
\end{figure}

\paragraph{Bounds on Universal theories:} In Fig.~\ref{fig:universal}, we show the bounds in the plane of the two independent directions in universal theories, see Sec.~\ref{universal}. We show the bounds for each separate process as well as the combined one. The coloured dashed lines show the approximate flat directions that cannot be probed at the interference level by the different processes. We see that all these flat directions are more aligned to the vertical than to the horizontal direction. This is the reason why our final bounds on the combination, $(\delta g_1^Z+W/\ctw^2)$, are much stronger than that on $(\delta\kappa_\gamma-\hat S+Y+W)$.   We also show the bounds from diboson production at  LEP  after shrinking the allowed region by a factor of 5 in both directions. We see that the HL-LHC  bounds are stronger than those from LEP  by at least an order of magnitude.  Our final bounds in the direction,  $(\delta\kappa_\gamma-\hat S+Y+W)$, are comparable to Ref.~\cite{Grojean:2018Diboson} but significantly stronger in the $(\delta g_1^Z+W/\ctw^2)$ direction. This is possibly because we have  also included the $W^{\pm}h/Zh$ channels and the fact that even the $W^{\pm}Z$ bounds of Ref.~\cite{Franceschini:2017xkh} included in this work  are stronger than those of Ref.~\cite{Grojean:2018Diboson}. 

\paragraph{Comparison with LEP $Z$-pole bounds:} We now compare our bounds with the LEP $Z$-pole bounds taking $c_T=c_{HWB}=0$, see Sec.~\ref{secanam}. We show this comparison in Table~\ref{tab:LEPcomparison} where we turn on the following linear combinations of the high-energy primaries one at a time: $c_{Hq}^{(3)}-c_{Hq}^{(1)},c_{Hq}^{(3)}+c_{Hq}^{(1)}, c_{Hu}, c_{Hd}$. This in turn switches on each of the $Z$-coupling deviations, $\delta g^Z_q$ in \eq{wilson} one at a time. This allows us to compare our bounds with the LEP $Z$-pole bounds~\cite{Falkowski:2014tna} assuming Minimal Flavour Violation~\cite{DAmbrosio:2002vsn}. Again, we see that the bounds  improve  by up to an order of magnitude.

\begin{table}[t]
    \centering
    \renewcommand{\arraystretch}{1.4} % Row height
    \begin{tabular}{c|c|c}
       Couplings & HL-LHC Projections  & LEP Bounds \\
       \hline
       \hline
        $\delta g^Z_{u_L}$ & $[-1.4,\;1.3] \times 10^{-4}$ & $ -0.0026 \pm 0.0016 $ \\
        \hline
        $\delta g^Z_{d_L}$ & $[-1.4,\;1.5] \times 10^{-4}$ & $  0.0023 \pm 0.001 $ \\
        \hline
        $\delta g^Z_{u_R}$ & $[-4.4,\;9.5] \times 10^{-4}$ & $ -0.0036 \pm 0.0035 $  \\
        \hline
        $\delta g^Z_{d_R}$ & $[-10.9,\; 7.8] \times 10^{-4}$ & $ 0.016 \pm 0.0052 $ \\
        \hline   
    \end{tabular}
    \caption{Comparison of bounds at 68\% C.L. from the combined fit with the existing LEP $Z$-pole bounds~\cite{Falkowski:2014tna}.}
    \label{tab:LEPcomparison}
\end{table}

\paragraph{EFT Validity:} Finally, let us comment on the validity of the EFT interpretation of our results. Fig.~\ref{fig:combined-fit} shows that the new physics scale probed by our bounds is greater than $3.5$ TeV, where  we have taken $g_H=g_q=1$ in \eq{pc}.  We see from Table~\ref{tab:processes_summary} that even the events with the highest centre-of-mass energy are  below 3.5 TeV.  Assessing EFT validity for the $W^+W^-$ and $W^{\pm}Z$ processes is more challenging as the binning variable is not the centre-of-mass energy of the hard subprocess. For the $W^+W^-$ case, we have checked in our Monte Carlo samples that keeping events only up to $m_{\ell^+ \ell^-}<1.2$ TeV removes most of the events with $W^+W^-$ invariant mass larger than 3.5 TeV. Finally, for the $W^{\pm}Z$ process, we use the results of Ref.~\cite{Franceschini:2017xkh} where it was reported that excluding events with $M_{W^{\pm}Z} > 3$ TeV hardly impacts the final bounds.

\section{Conclusions}\label{sec:concl}

We have identified the processes in Higgs and electroweak physics that give rise to SMEFT effects that grow with energy with respect to the SM and thus provide the strongest bounds on the new physics scale. This results in the list of processes mentioned in Table~\ref{tab:processes_summary}, namely the associated production of the Higgs boson, $pp \to W^{\pm}h \; \textrm{and} \; Zh$, diboson production, $pp \to W^+W^- \; \textrm{and} \; W^{\pm}Z$, and WBF Higgs production, $pp \to h jj$. Focussing only on the high-energy tails leads to a drastic reduction in the number of contributing operators and finally we are left with only the four high-energy primary operators of Table~\ref{tab:high-energy-primaries}.

As discussed in Sec.~\ref{sec:inputs}, for the $pp \to W^{\pm}Z,\; Zh,\;W^{\pm}h$ and $pp \to hjj$ processes, we use the existing  projections obtained in Refs.~\cite{Franceschini:2017xkh, Banerjee:2018bio, Banerjee:2019twi, Araz:2020zyh}. For the $pp \to W^+W^-$ process, we carry out a dedicated collider analysis in the $W \to \ell \nu$ $(\ell = e, \mu, \tau)$ decay channel that we describe in detail in Sec.~\ref{sec:WWanalysis}. Table~\ref{tab:processes_summary} provides the kinematical distribution used for each of these processes. Binning in these variables allows us to access the high-energy SMEFT effects from the operators in Table~\ref{tab:high-energy-primaries}.

We present our final results in Fig.~\ref{fig:combined-fit}, Fig.~\ref{fig:universal} and Table~\ref{tab:LEPcomparison}. In Fig.~\ref{fig:combined-fit} we visualise the future projections obtained by combining all the processes in the four-dimensional space of the high-energy primaries and present these bounds in all the six  two-dimensional planes. We find that  our final projections probe scales ranging from 3.5 -- 8 TeV. In Fig.~\ref{fig:universal} we present the same bounds in the plane relevant for universal theories. We find bounds that are at least an order of magnitude stronger than the LEP diboson bounds. Finally, in Table~\ref{tab:LEPcomparison}, we compare our final projections with $Z$-pole constraints from LEP. Once again, we find an improvement by up to an order of magnitude.

\section*{Acknowledgements}

The authors thank Guillelmo Gomez-Ceballos for providing us with the internal cut-flow tables and helping us validate our results against CMS. We also thank Disha Bhatia and Srimoy Bhattacharya for discussions during the early stages of this work. S. Bera and RSG acknowledge support from the Department of Atomic Energy (DAE), Government of India, under Project Identification Number RTI 4012. S. Banerjee acknowledges support from the Anusandhan National Research Foundation
(ANRF), Government of India, under Project ID ANRF/ECRG/2024/004088/PMS, and along with SS, from the DAE. The authors acknowledge the use of AI (Claude Opus 5.5 [Anthropic] and GPT Astra 6.3 [OpenAI]) for proofreading.

\bibliographystyle{JHEP}
\bibliography{SMEFT_References}
\end{document}